\documentclass[conference]{IEEEtran}
\IEEEoverridecommandlockouts
\usepackage{cite}
\usepackage{amsmath,amssymb,amsfonts}
\usepackage[colorlinks=true,
            linkcolor=blue,
            citecolor=blue,
            urlcolor=blue]{hyperref}
\usepackage{algorithmic}
\usepackage{graphicx}
\usepackage{textcomp}
\usepackage{xcolor}
\def\BibTeX{{\rm B\kern-.05em{\sc i\kern-.025em b}\kern-.08em
    T\kern-.1667em\lower.7ex\hbox{E}\kern-.125emX}}
\newif\ifarxiv
\arxivtrue

\begin{document}

\title{FockQKAN: Quantum Photonic\\
Kolmogorov--Arnold Networks
{
\ifarxiv
\thanks{The views expressed in this article are those of the authors and do not represent the views of Wells Fargo. This article is for informational purposes only. Nothing contained in this article should be construed as investment advice. Wells Fargo makes no express or implied warranties and expressly disclaims all legal, tax, and accounting implications related to this article.}
\fi
}
}

\ifarxiv
\author{
\IEEEauthorblockN{
    Yu-Chao Hsu$^{1,2}$,
    Kai-Ming Wu$^{2,3}$,
    Jiun-Cheng Jiang$^{4,5,6}$,
    Chun-Hua Lin$^{2,4}$,
    Yun-Yuan Wang$^{6}$,
    Tzung-Chi Huang$^{6}$,\\
    Tai-Yue Li$^{2}$,
    Simon See$^{7}$, 
    Kuan-Cheng Chen$^{8}$,
    Samuel Yen-Chi Chen$^{9}$,
    En-Jui Kuo$^{10}$,
    Hsi-Sheng Goan$^{3,4,5,11}$
}

\IEEEauthorblockA{
    $^{1}$School of Electrical Engineering, Korea Advanced Institute of Science and Technology, Daejeon, Korea
}

\IEEEauthorblockA{
    $^{2}$National Center for High-Performance Computing, National Institutes of Applied Research, Hsinchu, Taiwan
}
\IEEEauthorblockA{$^3$Graduate Institute of Applied Physics, National Taiwan University, Taipei, Taiwan}

\IEEEauthorblockA{$^4$Department of Physics and Center for Theoretical Physics, National Taiwan University, Taipei, Taiwan}
\IEEEauthorblockA{$^5$Center for Quantum Science and Engineering, National Taiwan University, Taipei, Taiwan}
\IEEEauthorblockA{$^6$NVIDIA AI Technology Center, NVIDIA Corp., Taipei, Taiwan}
\IEEEauthorblockA{$^{7}$NVIDIA AI Technology Center, NVIDIA Corp., Singapore, Singapore}

\IEEEauthorblockA{$^{8}$JIJ Inc., Rutherford Appleton Laboratory, Harwell Campus, OX11 0QX, UK}

\IEEEauthorblockA{$^{9}$Wells Fargo, New York, NY, USA}

\IEEEauthorblockA{
    $^{10}$Department of Electrophysics, National Yang Ming Chiao Tung University, Hsinchu, Taiwan
}

\IEEEauthorblockA{$^{11}$Physics Division, National Center for Theoretical Sciences, Taipei, Taiwan}

}

\else
\author{
Anonymous Authors
}
\fi

\maketitle

\begin{abstract}
Quantum-inspired Kolmogorov--Arnold networks (QKANs) use efficiently simulable single-qubit data re-uploading circuits to construct learnable edge functions. Building on this approach, we introduce FockQKAN, a photonic extension that implements these functions through data re-uploading in fixed-photon-number Fock space. The architecture alternates trainable linear-optical interferometers with mode-dependent phase encoding while preserving the edge-based structure of QKAN. In the single-photon regime, a photon distributed across $M$ optical modes encodes a $d=M$ qudit, providing a setting for investigating how Hilbert-space dimension shapes the spectral inductive bias of the activation functions. For the fixed phase-encoding scheme considered here, Fourier analysis gives a maximum candidate frequency of $rN(M-1)$ for $N$ photons, $M$ modes, and $r$ encoding stages. Photon number and mode count therefore provide complementary resources for broadening the candidate spectrum at fixed encoding depth, while attainable Fourier coefficients remain constrained by the input state, optical transformations, and observable. Exact classical simulations on three Feynman regression benchmarks and experimental datasets for quantum key distribution and quantum sensing show task-dependent predictive improvements for selected configurations. On the sensing benchmark, single-photon FockQKAN achieves 7.82\% and 6.34\% lower mean interpolation RMSE than approximately parameter-matched qubit QKAN and B-spline KAN baselines, respectively. These results extend the QKAN approach to higher-dimensional photonic activation models, providing a numerical foundation for future experimental investigations on optical quantum hardware.
\end{abstract}

\begin{IEEEkeywords}
Quantum machine learning, Kolmogorov--Arnold networks, QKAN, photonic quantum computing, quantum sensing.
\end{IEEEkeywords}

\section{Introduction}

Quantum computing (QC) and quantum machine learning (QML)~\cite{YC2025QKLSTM,Lin2026Meta,hsu2026rethinkQCL,lin2026QGAT,Huang2026Noise} are rapidly developing interdisciplinary fields that explore the use of quantum systems for computation and learning. In QML, parameterized quantum circuits (PQCs) serve as trainable models for tasks such as regression and classification~\cite{Benedetti2019Parameterized}. Classical inputs are encoded through data-dependent quantum gates, and the circuit parameters are optimized using training data. The design of data-encoding schemes and circuit architectures is therefore central to the development of expressive quantum learning models.

To this end, data re-uploading combines repeated data encoding with trainable quantum operations. Increasing the number of encoding layers allows these circuits to represent more complex nonlinear relationships while keeping the size of the quantum register fixed~\cite{PerezSalinas2020datareuploading}. From a Fourier-series perspective, repeated encoding can enrich the available frequency spectrum, while the circuit architecture constrains the attainable Fourier coefficients, together shaping the model's capacity for function approximation~\cite{Schuld2021dataencoding}.

In parallel, Kolmogorov--Arnold networks (KANs) represent multivariate functions through compositions and sums of learnable univariate functions~\cite{liu2025kan}. Inspired by the Kolmogorov--Arnold representation theorem, these networks assign the learnable functions to edges and sum their outputs at the nodes. Quantum-inspired Kolmogorov--Arnold networks (QKANs) retain this structure while using single-qubit data re-uploading circuits to implement the trainable edge functions~\cite{jiang2025quantum}. QKAN-based models have been explored for quantum-dynamics prediction~\cite{peng2026cmgqkan}, forecasting tasks involving solar cycles, and telecommunication traffic~\cite{hsu2026qkanlstm,peng2026gatedqkanfwp,peng2026trafficfwp}. Further applications include biosignal classification under federated learning~\cite{lin2026federatedbiosignal}, natural language generation~\cite{jiang2025quantum}, and quantum circuit generation~\cite{lin2026gqkae}.

Nevertheless, the QKAN construction considered here realizes each edge activation within a two-dimensional Hilbert space~\cite{jiang2025quantum} for high-performance validation. For fixed encoding generators and input scaling, enriching the frequency spectrum through additional data re-uploading entails an increase in circuit depth~\cite{Schuld2021dataencoding}. Higher-dimensional quantum systems offer a complementary resource through access to additional quantum levels, whose coherent control has been demonstrated in native qudit processors~\cite{Ringbauer2022}. In particular, single-qudit data re-uploading has demonstrated its applicability to nonlinear regression and multiclass classification~\cite{Wach2023singlequdit,farias2025quditquantum}. These developments motivate the investigation of higher-dimensional activation functions within the QKAN architecture as a step toward practical QML applications.

To bridge the gap between higher-dimensional quantum encoding and its implementation in trainable QKAN architectures\cite{yu2025shedding}, photonic quantum computing offers a physical platform based on multimode Fock states. For a fixed total photon number, the allowed photon occupation configurations across optical modes form a basis of the corresponding Fock space. Intuitively, each photon in the encoded mode contributes to the accumulated phase, so configurations with different occupations acquire different input-dependent phases. Consequently, photon number can serve as an additional encoding resource, enriching the accessible Fourier spectrum without requiring additional encoding layers~\cite{Gan2022Fock}.

Moreover, interferometer meshes composed of beam splitters and phase shifters enable programmable mode transformations~\cite{Clements_Optimal_2016,chen2025distributed}, whose experimental implementation has been demonstrated in reconfigurable integrated photonic circuits~\cite{Carolan2015Universal,yu2026extensible}.  In particular, the applicability of data re-uploading to bosonic systems has been demonstrated experimentally using a quantum classifier implemented on a silicon photonic integrated circuit~\cite{Takafumi2023DataReuploading,chen2026photonic}. Combined with phase encoding and measurement, these linear optical transformations yield nonlinear input-output mappings, circumventing the need for nonlinear optical elements in the processing circuit~\cite{Gan2022Fock}. These capabilities motivate incorporating Fock-space data re-uploading into trainable KAN edge functions as a photonic route to higher-dimensional quantum activation functions.

To circumvent the restriction to two-level activation circuits in the QKAN construction described above\cite{notton2025establishing}, we propose FockQKAN, a photonic quantum Kolmogorov--Arnold network that implements learnable univariate edge functions through Fock space data re-uploading. Specifically, the architecture alternates parameterized linear optical interferometers with data-dependent phase shifts acting on indistinguishable photons distributed across multiple optical modes. The evolution remains within a fixed photon number Fock space. We theoretically characterize the Fourier representations of the resulting activation functions and examine how photon number, optical mode count, and re-uploading depth influence their accessible frequency spectra. Furthermore, we evaluate FockQKAN on nonlinear function approximation tasks and applications in quantum key distribution and quantum sensing, with selected configurations achieving lower mean prediction errors than the evaluated baselines.

\section{Preliminaries}\label{sec:Pre}

\subsection{Quantum-inspired Kolmogorov--Arnold Networks}
\label{subsec:qkan}

Quantum-inspired Kolmogorov--Arnold networks (QKANs)~\cite{jiang2025quantum} extend the KAN framework~\cite{liu2025kan} by replacing conventional learnable edge functions with quantum variational activation functions (QVAFs). Specifically, each edge is associated with a data re-uploading circuit~\cite{Schuld2021dataencoding}, while the outputs of incoming edges are aggregated through summation.
Let $\mathbf{x}^{(l)}=(x_1^{(l)},\ldots,x_{n_l}^{(l)})$ denote the vector of node activations at layer $l$, where $n_l$ is the number of input nodes. The output of the $j$-th node in the subsequent layer is given by
\begin{equation}
    x_j^{(l+1)}
    =
    \sum_{i=1}^{n_l}
    \phi_{ji}^{(l)}
    \left(x_i^{(l)}\right),
    \qquad j=1,\ldots,n_{l+1},
    \label{eq:qkan_layer}
\end{equation}
where $x_i^{(l)}$ denotes the scalar activation of the $i$-th input node, and $\phi_{ji}^{(l)}$ represents the learnable activation function associated with the edge connecting the $i$-th input node to the $j$-th output node.

In the original QKAN, QVAFs are implemented using the DatA Re-Uploading ActivatioN (DARUAN) circuit, a single-qubit architecture that repeatedly encodes classical inputs between trainable unitary transformations.
For unweighted DARUAN, given $r$ data re-uploading repetitions, the circuit is expressed as
\begin{equation}
    U^{(r)}(x;\boldsymbol{\theta})
    =
    W^{(r+1)}
    \prod_{\ell=r}^{1}
    \left[S(x)W^{(\ell)}\right],
    \label{eq:daruan}
\end{equation}
where $\boldsymbol{\theta}=\{\boldsymbol{\theta}^{(\ell)}\}_{\ell=1}^{r+1}$ collects all trainable circuit parameters, and $W^{(\ell)}=W^{(\ell)}(\boldsymbol{\theta}^{(\ell)})$ denotes the trainable unitary transformation in the $\ell$-th block. The data-encoding operation $S(x)$ acts on a single qubit and is defined as
\begin{equation}
    S(x)=\exp(-ixH),
    \qquad
    H=\frac{\sigma_j}{2},
    \label{eq:single_qubit_encoding}
\end{equation}
where $\sigma_j\in\{\sigma_x,\sigma_y,\sigma_z\}$ is a Pauli operator and $H$ is the encoding Hamiltonian. The resulting quantum state is measured using a Pauli observable.

Each edge in a QKAN layer is associated with an independent DARUAN circuit, whose trainable parameters determine the corresponding activation function. Accordingly, the edge activation in Eq.~\eqref{eq:qkan_layer} is expressed as
\begin{equation}
    \phi_{ji}^{(l)}
    \left(x_i^{(l)}\right)
    =
    \langle 0|
    U^{(r)\dagger}
    \left(x_i^{(l)};\boldsymbol{\theta}_{ji}^{(l)}\right)
    \mathcal{O}
    U^{(r)}
    \left(x_i^{(l)};\boldsymbol{\theta}_{ji}^{(l)}\right)
    |0\rangle,
    \label{eq:qkan_edge_activation}
\end{equation}
where $\boldsymbol{\theta}_{ji}^{(l)}$ denotes the trainable parameters associated with the corresponding edge. The collection of each edge activation functions in the $l$-th layer is denoted by $\Phi_l=\left\{\phi_{ji}^{(l)}\right\}.
$
The overall QKAN network is therefore expressed as
\begin{equation}
    \mathbf{y}
    =
    \operatorname{QKAN}(\mathbf{x})
    =
    (\Phi_L\circ\Phi_{L-1}\circ\cdots\circ\Phi_1)(\mathbf{x}).
    \label{eq:qkan_network}
\end{equation}

Furthermore, the expressive power of variational quantum models can be analyzed through their Fourier representations. Schuld \textit{et al.}~\cite{Schuld2021dataencoding} showed that quantum models with data-encoding gates of the form $S(x)=e^{-ixH}$ can be expressed as partial Fourier series.
The accessible frequencies are determined by the eigenvalue differences of the encoding Hamiltonian $H$, whereas the Fourier coefficients depend on the trainable circuit transformations and observable $\mathcal{O}$.

For the single-qubit encoding in Eq.~\eqref{eq:single_qubit_encoding}, the eigenvalue spectrum is
$
\Lambda_H=\left\{-\frac{1}{2},\frac{1}{2}\right\}.
$
The corresponding eigenvalue-difference set is therefore
\begin{equation}
    \begin{aligned}
    \Delta_H
    &=
    \left\{
        \lambda-\lambda'
        \mid
        \lambda,\lambda'\in\Lambda_H
    \right\}\\
    &=
    \{-1,0,1\}.
    \end{aligned}
    \label{eq:qubit_frequency_difference}
\end{equation}

For the unweighted DARUAN circuit with $r$ data re-uploading repetitions, the resulting frequency spectrum is given by the $r$-fold Minkowski sum of $\Delta_H$:
\begin{equation}
    \begin{aligned}
    \Omega_A(r)
    &=
    \underbrace{
        \Delta_H+\cdots+\Delta_H
    }_{r\text{ times}}\\
    &=
    \left\{
        \sum_{\ell=1}^{r}m_\ell
        \;\middle|\;
        m_\ell\in\{-1,0,1\}
    \right\}\\
    &=
    \{-r,-r+1,\ldots,r-1,r\}.
    \end{aligned}
    \label{eq:qkan_unweighted_spectrum}
\end{equation}
Accordingly, the DARUAN activation admits a finite Fourier expansion:
\begin{equation}
    \phi_{\boldsymbol{\theta}}(x)
    =
    \sum_{\omega\in\Omega_A(r)}
    c_\omega(\boldsymbol{\theta})e^{i\omega x},
    \label{eq:qkan_fourier_expansion}
\end{equation}
where $c_\omega(\boldsymbol{\theta})$ denotes the Fourier coefficient associated with frequency $\omega$. The maximum frequency is thus
\begin{equation}
    K_{\max}
    =
    \max_{\omega\in\Omega_A(r)}|\omega|
    =
    r.
    \label{eq:qkan_max_frequency}
\end{equation}
The number of nonzero signed frequencies in $\Omega_A(r)$ is
\begin{equation}
    \left|\Omega_A(r)\setminus\{0\}\right|=2r.
    \label{eq:qkan_frequency_cardinality}
\end{equation}
Although $\Omega_A(r)$ specifies the accessible frequency set, the actual Fourier support may be a subset of this set, as some coefficients can vanish depending on the circuit parameters. Therefore, increasing the number of data re-uploading repetitions expands the accessible Fourier frequency range.

\subsection{Photonic Linear-Optical Circuits}
\label{subsec:photonic}
In this study, we adopt the Clements decomposition~\cite{Clements_Optimal_2016}, in which each tunable two-mode transformation is realized using a Mach--Zehnder interferometer (MZI) comprising two beam splitters (BSs) and controllable phase shifters (PSs). These components are arranged to form a programmable interferometer capable of implementing unitary transformations across multiple optical modes~\cite{Reck_Experimental_1994}.

A lossless $M$-mode interferometer is described by an 
$M\times M$ unitary matrix $U\in U(M)$. Following the 
Clements decomposition~\cite{Clements_Optimal_2016}, 
the unitary transformation is constructed using 
$L=M(M-1)/2$ MZIs and $M$ single-mode PSs:
\begin{equation}
    U
    =
    \left[
        \prod_{s=1}^{L}
        B_{m_s,n_s}(\theta_s)
    \right]
    \left[
        \prod_{k=1}^{M}
        \Phi_k(\varphi_k)
    \right],
    \label{eq:clements_decomposition}
\end{equation}
where $B_{m_s,n_s}(\theta_s)$ denotes the MZI transformation 
coupling optical modes $m_s$ and $n_s$, and 
$\Phi_k(\varphi_k)$ represents a phase shift applied to 
the $k$-th optical mode. Here, $\theta_s$ and $\varphi_k$ 
are the trainable parameters of the MZIs and PSs, respectively. 
The total number of continuous trainable parameters is
$  N_{\mathrm{params}}
    =
    L+M
    =
    \frac{M(M+1)}{2}.
$
The order of the transformations follows the rectangular mesh configuration. Consequently, the Clements-inspired rectangular mesh provides a programmable framework for implementing multimode unitary transformations using MZIs and PSs.

\begin{figure*}[t]
    \centering
    \vspace{-5pt}
    \includegraphics[width=\textwidth]{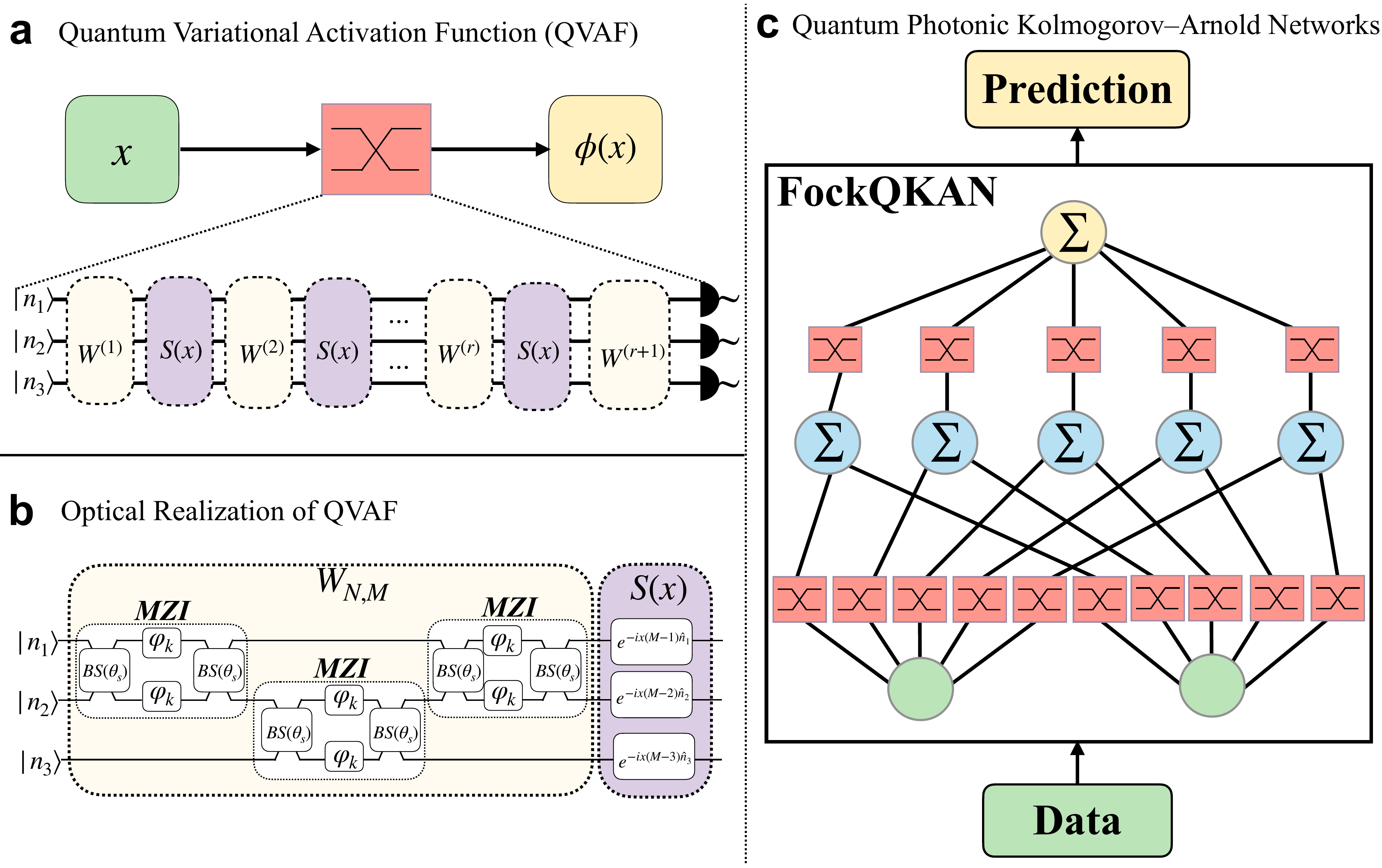}
    \caption{
    Schematic illustration of the FockQKAN architecture.
    \textbf{a}. Quantum variational activation function (QVAF)
    based on a Fock-space data re-uploading circuit, where
    trainable unitary transformations $W^{(\ell)}$ alternate
    with data-encoding operations $S(x)$ to produce the
    activation output $\phi_{N,M}(x)$.
    \textbf{b}. Optical implementation of the QVAF,
    illustrated using a three-mode configuration ($M=3$).
    The trainable transformations $W_{N,M}$ are implemented
    using a network of Mach--Zehnder interferometers (MZIs)
    following the Clements decomposition in
    Eq.~\eqref{eq:clements_decomposition}, while the
    data-encoding operations $S(x)$ are realized
    through mode-dependent phase shifts.
    \textbf{c}. Overall FockQKAN architecture, where
    each edge is represented by an independent photonic
    QVAF, and the outputs of incoming edges are summed
    at each node to generate the network prediction.
    }
    \label{fig:fockqkan_architecture}
\end{figure*}

\section{Method}

\subsection{Multi-photon Fock-space Representation}
\label{subsec:fock_representation}

We consider a Fock-state input consisting of $N$ indistinguishable
photons distributed among $M$ optical modes. The bosonic creation
and annihilation operators of mode $j$, denoted by
$\hat{a}_j^\dagger$ and $\hat{a}_j$, respectively, satisfy the
canonical commutation relations
$
[\hat{a}_j,\hat{a}_k^\dagger]=\delta_{jk},
[\hat{a}_j,\hat{a}_k]=
[\hat{a}_j^\dagger,\hat{a}_k^\dagger]=0.
$
The photon-number operator for mode $j$ is defined as
$\hat{n}_j=\hat{a}_j^\dagger\hat{a}_j$.
The input state is expressed as
\begin{equation}
    |\psi_{\mathrm{in}}\rangle
    =
    |n_1,n_2,\ldots,n_M\rangle
    =
    \prod_{j=1}^{M}
    \frac{(\hat{a}_j^\dagger)^{n_j}}{\sqrt{n_j!}}
    |\mathrm{vac}\rangle,
    \label{eq:fock_basis}
\end{equation}
where $|\mathrm{vac}\rangle$ denotes the vacuum state and
$n_j$ is the photon occupation number of mode $j$.
The fixed-$N$ photon-number Hilbert space is spanned by all possible photon occupation configurations:
\begin{equation}
    \mathcal{H}_{N,M}
    =
    \operatorname{span}
    \left\{
        |n_1,\ldots,n_M\rangle
        \;\middle|\;
        n_j\in\mathbb{N}_0,\;
        \sum_{j=1}^{M}n_j=N
    \right\}.
    \label{eq:fock_hilbert}
\end{equation}
The dimension of this Hilbert space is determined by the number of possible photon distributions among the $M$ modes, given by
$
d_{N,M}
    =
\dim(\mathcal{H}_{N,M})
    =
    \binom{N+M-1}{N}.
$

\subsection{Fock-space Data Re-uploading QKAN}
\label{subsec:fockqkan}

Building on the Fock-space representation, we extend the QVAF mechanism introduced in QKAN to a photonic system of $N$ photons in $M$ optical modes. We define the data-encoding Hamiltonian as $H_{\mathrm{enc}}^{(N,M)}=\sum_{j=1}^{M}(M-j)\hat{n}_j$, with the corresponding data-encoding unitary $S_{N,M}(x)=\exp[-ixH_{\mathrm{enc}}^{(N,M)}]$. Because the photon-number operators commute, this unitary factorizes into independent phase shifts on the optical modes:
\begin{equation}
    S_{N,M}(x)
    =
    \prod_{j=1}^{M}
    \exp\left[-ix(M-j)\hat{n}_j\right].
    \label{eq:fock_encoding_product}
\end{equation}
Each factor applies a phase shift of $(M-j)x$ to mode $j$.
Consequently, a Fock state $|n_1,\ldots,n_M\rangle$ acquires a total phase of $-x\sum_{j=1}^{M}(M-j)n_j$, determined by its photon occupation pattern.

Following the data re-uploading structure in Eq.~\eqref{eq:daruan}, we construct a photonic circuit comprising $r$ data-encoding stages interleaved with $r+1$ trainable optical unitaries. The resulting circuit unitary on $\mathcal{H}_{N,M}$ is
\begin{equation}
    U_{N,M}^{(r)}(x;\boldsymbol{\Theta})
    =
    W_{N,M}^{(r+1)}
    \prod_{\ell=r}^{1}
    \left[
        S_{N,M}(x)W_{N,M}^{(\ell)}
    \right],
    \label{eq:fock_dru}
\end{equation}
where $W_{N,M}^{(\ell)}$, with $\ell=1,\ldots,r+1$, denotes the $\ell$-th trainable optical unitary, and $\boldsymbol{\Theta}$ collects the trainable parameters of all optical layers. The ordered product places larger values of $\ell$ to the left, so that $W_{N,M}^{(1)}$ acts first. Each $W_{N,M}^{(\ell)}$ is implemented by an $M$-mode interferometer, whose mode transformation induces a unitary on $\mathcal{H}_{N,M}$ through its $N$-fold symmetric-power representation.

The Fock-space circuit defines a QVAF through the expectation value of a Hermitian observable $\mathcal{O}_{N,M}$:
\begin{equation}
    \phi_{N,M}(x;\boldsymbol{\Theta})
    =
    \langle\psi_{\mathrm{in}}|
    U_{N,M}^{(r)\dagger}(x;\boldsymbol{\Theta})
    \mathcal{O}_{N,M}
    U_{N,M}^{(r)}(x;\boldsymbol{\Theta})
    |\psi_{\mathrm{in}}\rangle,
    \label{eq:fock_activation}
\end{equation}
where $|\psi_{\mathrm{in}}\rangle$ is the input Fock state defined in Eq.(\ref{eq:fock_basis}) and $\mathcal{O}_{N,M}$ acts on $\mathcal{H}_{N,M}$. By assigning an independently parameterized Fock-space variational activation to each edge, we obtain a photonic extension of QKAN, which we term \textit{FockQKAN}. As illustrated in Fig.~\ref{fig:fockqkan_architecture}, the proposed architecture preserves the edge-based activation structure of QKAN while implementing each activation through data re-uploading in the fixed-$N$, $M$-mode Fock space $\mathcal{H}_{N,M}$.
 Each node sums the outputs of its incoming edge activations, giving the layer transformation
\begin{equation}
    x_j^{(l+1)}
    =
    \sum_{i=1}^{n_l}
    \phi_{N,M;ji}^{(l)}
    \left(
        x_i^{(l)};
        \boldsymbol{\Theta}_{ji}^{(l)}
    \right),
    \qquad
    j=1,\ldots,n_{l+1},
    \label{eq:fockqkan_layer}
\end{equation}
where $n_l$ is the width of layer $l$, and $\boldsymbol{\Theta}_{ji}^{(l)}$ denotes the trainable optical parameters of the edge connecting node $i$ in layer $l$ to node $j$ in layer $l+1$.

To characterize the Fourier frequencies permitted by the proposed encoding, we first examine the spectrum of $H_{\mathrm{enc}}^{(N,M)}$. Each Fock basis state $|\mathbf{n}\rangle=|n_1,\ldots,n_M\rangle$ is an eigenstate of the encoding Hamiltonian, satisfying $H_{\mathrm{enc}}^{(N,M)}|\mathbf{n}\rangle=\lambda_{\mathbf{n}}|\mathbf{n}\rangle$, where $\lambda_{\mathbf{n}}=\sum_{j=1}^{M}(M-j)n_j$.
Under the fixed-photon-number constraint $\sum_{j=1}^{M}n_j=N$, the smallest and largest eigenvalues are $0$ and $N(M-1)$, respectively. Every integer between these limits is realized by at least one photon occupation configuration. The set of distinct eigenvalues is therefore $\Lambda_{N,M}=\{0,1,\ldots,N(M-1)\}$.

Following the Fourier analysis in Sec.~\ref{subsec:qkan}, a single data-encoding stage contributes frequencies drawn from the eigenvalue-difference set
\begin{equation}
    \begin{aligned}
        \Delta_{N,M}
        &=
        \left\{
            \lambda-\lambda'
            \;\middle|\;
            \lambda,\lambda'\in\Lambda_{N,M}
        \right\}\\
        &=
        \left\{-N(M-1),\ldots,N(M-1)\right\}.
    \end{aligned}
    \label{eq:fock_frequency_difference}
\end{equation}
For a circuit containing $r$ data-encoding stages, the candidate frequencies are obtained by adding $r$ elements of $\Delta_{N,M}$. Thus, the candidate Fourier spectrum is the $r$-fold Minkowski sum
\begin{equation}
    \begin{aligned}
        \Omega_A^{(N,M)}(r)
        &=
        \underbrace{
            \Delta_{N,M}+\cdots+\Delta_{N,M}
        }_{r\text{ times}}\\
        &=
        \left\{-rN(M-1),\ldots,rN(M-1)\right\}.
    \end{aligned}
    \label{eq:fock_fourier_spectrum}
\end{equation}
Accordingly, the Fock-space activation admits a finite Fourier expansion analogous to Eq.~\eqref{eq:qkan_fourier_expansion}.
The largest absolute frequency in the candidate spectrum is
\begin{equation}
    K_{\max}^{(N,M)}
    =
    \max_{\omega\in\Omega_A^{(N,M)}(r)}|\omega|
    =
    rN(M-1),
    \label{eq:fock_max_frequency}
\end{equation}
and the number of nonzero signed candidate frequencies is
\begin{equation}
    \left|\Omega_A^{(N,M)}(r)\setminus\{0\}\right|
    =
    2rN(M-1).
    \label{eq:fock_frequency_cardinality}
\end{equation}
Here, positive and negative frequencies are counted separately, and the zero-frequency component is excluded.

Compared with the single-qubit QKAN encoding in Sec.~\ref{subsec:qkan}, FockQKAN increases the maximum candidate frequency from $r$ to $rN(M-1)$ and the number of nonzero signed candidate frequencies from $2r$ to $2rN(M-1)$. This scaling follows from the spectral span of the photonic encoding Hamiltonian, allowing the candidate frequency range to be extended through the photon number $N$ and mode number $M$. For $N(M-1)>1$, the broader candidate spectrum offers greater potential Fourier expressivity than single-qubit QKAN at the same re-uploading depth. Notably, when $N=1$, the single-photon subspace $\mathcal{H}_{1,M}$ is $M$-dimensional, and each edge circuit corresponds to a single-qudit implementation with dimension $d=M$~\cite{Wach2023singlequdit}.

\section{Experimental Setup}

The numerical experiments use PyTorch~\cite{paszke2019pytorchimperativestylehighperformance}, MerLin~\cite{notton2026merlin}, and NVIDIA CUDA-Q~\cite{kim2023cuda}. MerLin is an open-source framework for photonic and hybrid quantum machine learning that enables differentiable simulation of photonic quantum circuits within PyTorch. The QKAN baseline is adapted from the publicly available GitHub implementation~\cite{jiang2025qkan_github}, and we use the \textit{{cuTensorNet}} from \textit{cuQuantum SDK}~\cite{cuQuantum} to optimize contraction path within the tensor network representation of a QKAN layer, reducing computational cost during circuit simulation. The Feynman experiments are performed on an NVIDIA Tesla V100 GPU, while the QKD and quantum-sensing experiments use CPUs with exact circuit simulation, including a batched photonic simulator. Circuit probabilities are evaluated without finite-shot sampling or hardware noise; the experimental measurements retain their inherent noise.

\begin{figure*}[t]
    \centering
    \includegraphics[width=\textwidth]{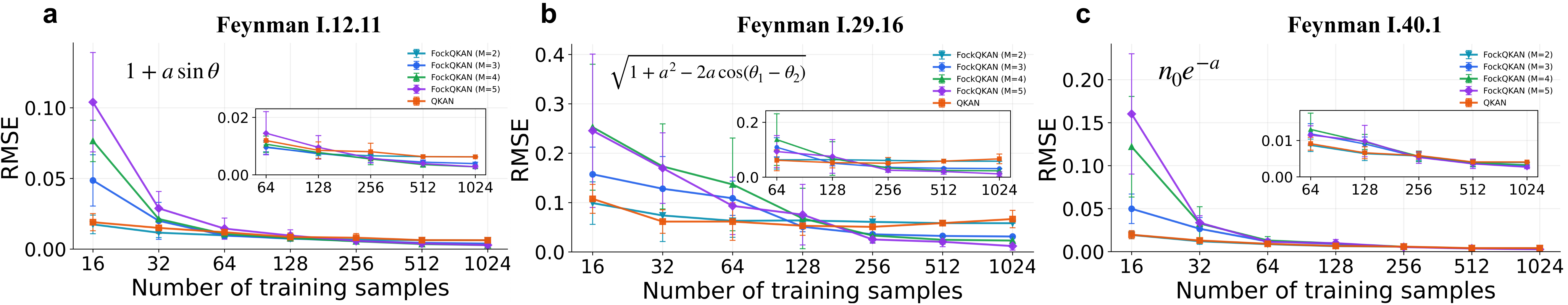}
    \caption{Comparison of test RMSE between FockQKAN and QKAN across three benchmark functions. 
    \textbf{a}, \textbf{b}, and \textbf{c} correspond to Feynman benchmark functions I.12.11, I.29.16, and I.40.1, respectively. 
    For FockQKAN, the photon number is fixed at $N=1$, while the number of optical modes is varied as $M\in\{2,3,4,5\}$. 
    The models are evaluated using seven different training sample sizes $\in\{16,32,64,128,256,512,1024\}$. 
    The vertical axis represents the test RMSE, allowing comparison of model performance under different training data sizes.}
    \label{fig:fockqkan_rmse}
\end{figure*}

\subsection{Feynman Dataset}

We select three functions from the Feynman dataset~\cite{Udrescu2020Feynman} as benchmarks, namely I.12.11 ($1+a\sin\theta$), I.29.16 ($\sqrt{1+a^2-2a\cos(\theta_1-\theta_2)}$), and I.40.1 ($n_0e^{-a}$), each expressed in dimensionless form.
For each function, we randomly sample 1,000 training points and 1,000 test points, with all input variables restricted to $[0,1]$, and add $10\%$ Gaussian noise to the target values. All models are trained for 200 epochs using the L-BFGS optimizer.

To investigate the effects of optical modes and photon numbers on model performance, we evaluate FockQKAN with $M \in \{2,3,4,5\}$ optical modes, $N \in \{1,2,3,4\}$ photons and $r=1$.  Throughout the experiments, we employ a bunched Fock state as the input state, where all $N$ photons are initially prepared in the first optical mode~\cite{Zapletal2021,Park2023Realization}, i.e., $|\psi_0\rangle=|N,0,\ldots,0\rangle$. For a consistent comparison, both FockQKAN and the baseline QKAN adopt the same network architectures. Specifically, the network shape $[2,2,1]$ is used for I.12.11 and I.40.1, while $[3,2,3,1]$ is employed for I.29.16, where each entry denotes the number of nodes in the corresponding layer.

The baseline QKAN contains 24 trainable parameters for I.12.11 and I.40.1 and 60 for I.29.16. For the configurations considered here, FockQKAN uses $M(M-1)$ times as many trainable parameters as the baseline QKAN with the same network topology. Its parameter count therefore increases with the optical mode number $M$ but remains independent of the photon number $N$.

\subsection{QKD Dataset}
\label{subsec:qkd_dataset}

We jointly predict secure key rate (SKR) and quantum bit error rate (QBER) using Horgan \textit{et al.}'s experimental quantum key distribution dataset~\cite{horgan2026qkd}, comprising 42,115 measurements at 806 settings across Toshiba LE production/research, ID Quantique Clavis3, and ClavisXGR, collected without coexisting classical traffic. Each setting forms one example by separately averaging the available measurements for each target. For Toshiba research, we exclude 67 apparent outage measurements and treat zero QBER at zero SKR as missing. The targets are $\ln(1+\overline{\mathrm{SKR}}/(1\,\mathrm{bps}))$ and mean QBER; the inputs are attenuation and four one-hot platform indicators.

Within each platform, groups of ten neighbouring attenuation settings receive a fixed random 7:2:1 training/validation/test split. An incomplete final group is first merged with the preceding group and divided proportionally. The Toshiba research setting at 29.2~dB is excluded from test evaluation because its QBER target is unavailable after preprocessing. We therefore use 565 training settings, 160 validation settings, and a common set of 80 test settings for both SKR and QBER evaluation. All test settings lie within their platform's training attenuation range, so evaluation concerns local interpolation. Input scaling to $[-1,1]$ and target standardization use training settings only.

Both models use network shape $[5,8,2]$ and one data re-uploading stage per edge. FockQKAN uses $M\in\{2,3,4\}$ modes and $N\in\{1,2,3\}$ photons, with $|N,0,\ldots,0\rangle$ for input and detection. QKAN has 336 trainable parameters; FockQKAN has 560, 1,456, and 2,800 for $M=2,3,4$, respectively, independent of $N$.
We train five initializations with full-batch L-BFGS for at most 100 outer epochs (early-stopping patience 20), selecting checkpoints by joint validation loss. The loss equally weights the MSEs of the standardized targets, each averaged over available settings. During training and validation, missing QBER targets are excluded only from QBER loss and metrics.

\subsection{Quantum Sensing Dataset}
\label{subsec:qsensing_dataset}

We predict the click probability of a single nitrogen-vacancy (NV) centre from inter-pulse delay $\tau$, detuning $f_B$, and phase offset $\phi$, using the experimental Ramsey dataset of Youssry \textit{et al.}~\cite{youssry2026bayesian}. Detuning groups remain intact across training (97 detunings, 5,888 measurements), validation (24, 1,568), interpolation test (24, 1,312), and extrapolation test (14, 864). Extrapolation uses $|f_B|\geq4.5$~MHz; remaining detunings receive a fixed random partition. Input min--max scaling to $[-1,1]$ and target standardization use training data only. Previously examined test partitions are reused with fresh initializations.

All models learn $(\tau,f_B,\phi)\mapsto(a_1,\ldots,a_5)$ and share a physically normalized graybox readout. With $\tau$ in $\mu\mathrm{s}$, $f_B$ in MHz, and $\phi$ in radians, define $\theta=2\pi f_B\tau+\phi$, $U_{\mathrm{R}}=R_x(\pi/2)R_z(\theta)R_x(\pi/2)$, and $\rho_{\mathrm{R}}=U_{\mathrm{R}}|0\rangle\langle0|U_{\mathrm{R}}^\dagger$, where $R_j(\alpha)=e^{-i\alpha\sigma_j/2}$. Imperfections enter through $W=e^{ia_1\sigma_z}e^{ia_2\sigma_y}e^{ia_3\sigma_z}$ and $\mathcal{O}_{\mathrm{eff}}=W\operatorname{diag}(\sin a_4,\sin a_5)W^\dagger$. Its eigenvalues lie in $[-1,1]$ without requiring zero trace, so $\widehat z=\operatorname{tr}(\mathcal{O}_{\mathrm{eff}}\rho_{\mathrm{R}})\in[-1,1]$ and
\begin{equation}
    \widehat P=\frac{P_0+P_1}{2}+\frac{P_0-P_1}{2}\widehat z,
    \label{eq:qsensing_readout}
\end{equation}
where $P_0,P_1$ are calibrated click probabilities for $|0\rangle,|1\rangle$, used only in the readout alongside unscaled controls. Our unitary normalization, bounded observable, split, and training differ from the released implementation of Ref.~\cite{youssry2026bayesian}.

FockQKAN uses shape $[3,4,5]$, the data encoding defined in Eq.~\eqref{eq:fock_encoding_product}, and $|100\rangle$ for input and detection (832 parameters). Qubit QKAN and B-spline KAN use shape $[3,10,5]$ and 800 parameters each, giving FockQKAN 4\% more parameters. Qubit QKAN uses three re-uploading stages and exact simulation; both quantum models fix the scale to $\pi/2$ at every layer. B-spline KAN uses cubic splines on a fixed grid of size 5.

Using seeds 201--203, we select among Adam (learning rates 0.001, 0.01) and L-BFGS (learning rate 1) by the mean of each run's minimum validation MSE. This selects L-BFGS for both quantum models and Adam at 0.001 for B-spline KAN; selected configurations are retrained from scratch with seeds 301--305. Training uses full batches on CPU in double precision to minimize the MSE of the standardized target, retaining the checkpoint with the lowest validation loss. L-BFGS allows 400 outer epochs with patience 40, and Adam allows 4,000 epochs with patience 1,000; patience counts epochs without strict validation improvement. Models share a nominal budget of 4,000 objective/gradient evaluations (Adam steps or L-BFGS closures), although L-BFGS can reach 4,001 and actual computational costs differ.

We estimate 95\% intervals from the 2.5th and 97.5th percentiles of 10,000 crossed seed/whole-detuning bootstrap draws shared across models. Each draw independently resamples five seed labels and whole detuning groups (24 interpolation or 14 extrapolation groups) with replacement, using one common detuning draw across sampled seeds. RMSE is recomputed over sampled measurements for each run, retaining group multiplicities, then averaged across sampled seeds. Shared seed labels do not imply identical initializations. Intervals condition on the dataset, split, and selected optimizers; optimizer-selection uncertainty is not resampled.

\begin{table}[h]
\vspace{-10pt}
\centering
\small
\setlength{\tabcolsep}{2pt}
\renewcommand{\arraystretch}{1.3}
\caption{Test RMSE on I.12.11 across five seeds, reported as mean $\pm$ sample standard deviation ($\times 10^{-3}$).
The lowest and second-lowest mean RMSEs are shown in bold and underlined, respectively.}
\label{tab:i1211_rmse_grid}
\resizebox{\columnwidth}{!}{%
\begin{tabular}{@{}lcccc@{}}
    \hline
    Model / Modes & $N=1$ & $N=2$ & $N=3$ & $N=4$ \\
    \hline
    FockQKAN, $M=2$
    & $5.967 \pm 0.389$
    & $8.015 \pm 7.048$
    & $16.979 \pm 7.346$
    & $19.192 \pm 9.575$ \\

    FockQKAN, $M=3$
    & $3.648 \pm 0.826$
    & $3.502 \pm 0.472$
    & $6.698 \pm 6.482$
    & $6.079 \pm 6.435$ \\

    FockQKAN, $M=4$
    & $\underline{3.076 \pm 0.487}$
    & $3.439 \pm 0.989$
    & $9.739 \pm 8.997$
    & $15.679 \pm 7.154$ \\

    FockQKAN, $M=5$
    & {\boldmath $2.768 \pm 0.480$}
    & $3.170 \pm 0.677$
    & $3.609 \pm 1.071$
    & $11.262 \pm 7.618$ \\

    \hline
    Baseline (Qubit QKAN)
    & \multicolumn{4}{c}{$5.977 \pm 0.393$} \\
    \hline
\end{tabular}%
}
\end{table}

\begin{table}[h]
\centering
\small
\setlength{\tabcolsep}{2pt}
\renewcommand{\arraystretch}{1.3}
\caption{Test RMSE on I.29.16 across five seeds, reported as mean $\pm$ sample standard deviation ($\times 10^{-2}$). 
The lowest and second-lowest mean RMSEs are shown in bold and underlined, respectively.}
\label{tab:i2916_rmse_grid}
\resizebox{\columnwidth}{!}{%
\begin{tabular}{@{}lcccc@{}}
    \hline
    Model / Modes & $N=1$ & $N=2$ & $N=3$ & $N=4$ \\
    \hline
    FockQKAN, $M=2$
    & $4.255 \pm 2.301$
    & $2.698 \pm 1.532$
    & $4.166 \pm 3.712$
    & $3.881 \pm 3.278$ \\

    FockQKAN, $M=3$
    & {\boldmath $0.853 \pm 0.116$}
    & $\underline{1.251 \pm 0.721}$
    & $1.525 \pm 0.855$
    & $6.909 \pm 4.600$ \\

    FockQKAN, $M=4$
    & $1.886 \pm 1.109$
    & $2.119 \pm 0.790$
    & $3.769 \pm 1.694$
    & $5.575 \pm 5.060$ \\

    FockQKAN, $M=5$
    & $2.359 \pm 0.277$
    & $1.998 \pm 0.119$
    & $4.053 \pm 3.497$
    & $13.693 \pm 9.253$ \\

    \hline
    Baseline (Qubit QKAN)
    & \multicolumn{4}{c}{$2.198 \pm 2.069$} \\
    \hline
\end{tabular}%
}
\end{table}

\begin{table}[h]
\centering
\small
\setlength{\tabcolsep}{2pt}
\renewcommand{\arraystretch}{1.3}
\caption{Test RMSE on I.40.1 across five seeds,
reported as mean $\pm$ sample standard deviation
($\times 10^{-3}$).
$M$ and $N$ denote the numbers of modes and photons,
respectively. The lowest and second-lowest mean RMSEs
are shown in bold and underlined, respectively.}
\label{tab:i401_rmse_comparison}
\resizebox{\columnwidth}{!}{%
\begin{tabular}{@{}lcccc@{}}
    \hline
    Model / Modes & $N=1$ & $N=2$ & $N=3$ & $N=4$ \\
    \hline
    FockQKAN, $M=2$
    & $3.781 \pm 0.322$
    & $5.336 \pm 4.356$
    & $4.182 \pm 1.148$
    & $12.065 \pm 8.611$ \\

    FockQKAN, $M=3$
    & $2.928 \pm 0.464$
    & $3.600 \pm 0.887$
    & $3.683 \pm 0.948$
    & $4.643 \pm 3.038$ \\

    FockQKAN, $M=4$
    & $\mathbf{2.772 \pm 0.414}$
    & $2.984 \pm 0.353$
    & $3.183 \pm 1.193$
    & $13.137 \pm 22.039$ \\

    FockQKAN, $M=5$
    & $\underline{2.795 \pm 0.850}$
    & $3.064 \pm 0.310$
    & $4.956 \pm 2.938$
    & $5.296 \pm 3.046$ \\
    \hline
    Baseline (Qubit QKAN)
    & \multicolumn{4}{c}{$3.838 \pm 0.212$} \\
    \hline
\end{tabular}%
}
\end{table}

\vspace{-10pt}
\section{Result}
\label{subsec:qsensing_results}

Fig.~\ref{fig:fockqkan_rmse} examines the sample efficiency of single-photon FockQKAN~\cite{Rambach2026Photonic} with $M\in\{2,3,4,5\}$, corresponding to single-qudit activations of dimension $d=M$. For I.12.11 and I.40.1, $M=2$ gives errors comparable to QKAN across the evaluated sample sizes. Larger mode counts generally incur higher errors on the smallest training sets, with differences diminishing as the data increase. For I.29.16, $M=4$ and $M=5$ initially give higher errors than QKAN but fall below it at 256, 512, and 1024 training samples. These trends indicate a task-dependent trade-off between performance with limited data and accuracy with larger training sets.

Tables~\ref{tab:i1211_rmse_grid}--\ref{tab:i401_rmse_comparison} report mean test RMSE and sample standard deviation across five seeds for each $(M,N)$ configuration. For I.12.11 at $N=1$, the mean error decreases monotonically with $M$: $(M,N)=(5,1)$ gives the lowest mean, $(2.768\pm0.480)\times10^{-3}$, compared with $(5.977\pm0.393)\times10^{-3}$ for QKAN; $(4,1)$ ranks second.

For I.29.16, $(M,N)=(3,1)$ gives the lowest mean, $(0.853\pm0.116)\times10^{-2}$, compared with $(2.198\pm2.069)\times10^{-2}$ for QKAN; $(3,2)$ ranks second. At $N=1$, increasing $M$ beyond 3 raises the mean error. Adding a second photon lowers the mean error for $M=2$ and $M=5$, but neither surpasses $(3,1)$.
For I.40.1, $(M,N)=(4,1)$ and $(5,1)$ give similar means of $(2.772\pm0.414)\times10^{-3}$ and $(2.795\pm0.850)\times10^{-3}$, ranking first and second, respectively, below QKAN's $(3.838\pm0.212)\times10^{-3}$. At every mode count, $N=1$ gives the lowest mean error.

Tables~\ref{tab:qkd_width8_rmse_grid} and~\ref{tab:qkd_width8_qber_grid} report the SKR and QBER prediction errors on the same 80 test settings. FockQKAN achieves lower mean test SKR error than qubit QKAN, with the largest improvements near the key-rate cutoff. QBER errors are similar across models. Because one atypical measurement strongly affects QBER RMSE, we also report mean absolute error (MAE), which is less sensitive to outliers. Both QBER metrics are expressed in percentage points.

\begin{table}[h]
\centering
\small
\setlength{\tabcolsep}{2pt}
\renewcommand{\arraystretch}{1.3}
\caption{Test RMSE of log-transformed mean SKR on the QKD characterisation
task across five seeds, reported as mean $\pm$ sample standard deviation.
Metrics use the same 80 test settings as the QBER evaluation.
All models use shape $[5,8,2]$. The lowest and second-lowest observed
mean RMSEs are shown in bold and underlined, respectively.}
\label{tab:qkd_width8_rmse_grid}
\resizebox{\columnwidth}{!}{%
\begin{tabular}{@{}lccc@{}}
    \hline
    Model / Modes & $N=1$ & $N=2$ & $N=3$ \\
    \hline
    FockQKAN, $M=2$
    & $0.3634 \pm 0.0045$
    & $0.3576 \pm 0.0060$
    & $0.3419 \pm 0.0107$ \\

    FockQKAN, $M=3$
    & $0.3504 \pm 0.0053$
    & $0.3401 \pm 0.0110$
    & $\underline{0.2830 \pm 0.0661}$ \\

    FockQKAN, $M=4$
    & $0.3296 \pm 0.0115$
    & $\mathbf{0.2543 \pm 0.0590}$
    & $0.2840 \pm 0.0768$ \\

    \hline
    Baseline (Qubit QKAN)
    & \multicolumn{3}{c}{$0.3718 \pm 0.0051$} \\
    \hline
\end{tabular}%
}
\end{table}

\begin{table}[h]
\centering
\small
\setlength{\tabcolsep}{2pt}
\renewcommand{\arraystretch}{1.3}
\caption{Test QBER errors in percentage points for the width-eight
models, reported as mean $\pm$ sample standard deviation across five
seeds. Metrics use the same 80 test settings as the SKR evaluation.
The lowest and second-lowest observed means within each metric are
shown in bold and underlined, respectively.}
\label{tab:qkd_width8_qber_grid}
\resizebox{\columnwidth}{!}{%
\begin{tabular}{@{}lccc@{}}
    \hline
    \multicolumn{4}{c}{(a) QBER RMSE (percentage points)} \\
    \hline
    Model / Modes & $N=1$ & $N=2$ & $N=3$ \\
    \hline
    FockQKAN, $M=2$
    & $0.5582 \pm 0.0067$
    & $0.5524 \pm 0.0054$
    & $0.5516 \pm 0.0170$ \\

    FockQKAN, $M=3$
    & $0.5600 \pm 0.0046$
    & $0.5488 \pm 0.0029$
    & $\mathbf{0.5435 \pm 0.0121}$ \\

    FockQKAN, $M=4$
    & $0.5516 \pm 0.0065$
    & $\underline{0.5464 \pm 0.0131}$
    & $0.5469 \pm 0.0126$ \\

    \hline
    Baseline (Qubit QKAN)
    & \multicolumn{3}{c}{$0.5502 \pm 0.0097$} \\
    \hline
    \multicolumn{4}{c}{(b) QBER MAE (percentage points)} \\
    \hline
    Model / Modes & $N=1$ & $N=2$ & $N=3$ \\
    \hline
    FockQKAN, $M=2$
    & $0.1437 \pm 0.0015$
    & $\mathbf{0.1420 \pm 0.0011}$
    & $0.1448 \pm 0.0062$ \\

    FockQKAN, $M=3$
    & $0.1430 \pm 0.0029$
    & $0.1434 \pm 0.0035$
    & $0.1436 \pm 0.0030$ \\

    FockQKAN, $M=4$
    & $0.1435 \pm 0.0029$
    & $\underline{0.1425 \pm 0.0038}$
    & $0.1477 \pm 0.0041$ \\

    \hline
    Baseline (Qubit QKAN)
    & \multicolumn{3}{c}{$0.1435 \pm 0.0010$} \\
    \hline
\end{tabular}%
}
\end{table}

On the quantum-sensing benchmark, single-photon FockQKAN achieves 7.82\% and 6.34\% lower mean interpolation RMSE than the approximately parameter-matched qubit QKAN and B-spline KAN baselines, respectively, with lower errors in all five evaluation seeds.

Table~\ref{tab:qsensing_rmse} reports the arithmetic mean and sample standard deviation of the five per-run RMSEs, each computed over all measurements in a test partition. Relative reductions use these mean RMSEs.

\begin{table}[htbp]
\centering
\setlength{\tabcolsep}{3pt}
\caption{Quantum sensing RMSE ($\times10^{-4}$ of raw click probability): mean $\pm$ sample standard deviation over seeds 301--305. The lowest interpolation and extrapolation means are shown in bold and underlined, respectively.}
\label{tab:qsensing_rmse}
\begin{tabular}{@{}lccc@{}}
    \hline
    Model & Params. & Interpolation & Extrapolation \\
    \hline
    FockQKAN & 832 & $\mathbf{3.1664} \pm 0.2642$ & $2.6728 \pm 0.3291$ \\
    Qubit QKAN~\cite{jiang2025quantum} & 800 & $3.4350 \pm 0.1940$ & $2.7868 \pm 0.6166$ \\
    B-spline KAN~\cite{liu2025kan} & 800 & $3.3809 \pm 0.2883$ & $\underline{2.3724} \pm 0.2805$ \\
    \hline
\end{tabular}
\end{table}

The 95\% bootstrap intervals for the interpolation RMSE difference (FockQKAN minus baseline) are $[-0.7899,+0.1319]\times10^{-4}$ against qubit QKAN and $[-0.7637,+0.1555]\times10^{-4}$ against KAN. Both include zero, so the observed mean reductions do not establish statistical superiority.

For extrapolation, B-spline KAN has the lowest mean RMSE and outperforms FockQKAN in all five seeds. The corresponding RMSE-difference interval, $[+0.0108,+0.6838]\times10^{-4}$, excludes zero in favor of KAN.

The advantage is specific to the evaluated interpolation setting and does not establish general parameter efficiency or improved magnetic-field sensitivity. These single-photon results establish neither a multiphoton mechanism nor computational quantum advantage.

\section{Discussion}

In this work, we introduced FockQKAN, a photonic extension of QKAN that implements learnable edge activations through Fock-space data re-uploading. Its candidate Fourier spectrum expands with photon number, mode number, and re-uploading depth, offering flexibility in designing expressive activation functions. Numerical evaluations on Feynman benchmarks and applications in quantum key distribution and quantum sensing demonstrate promising predictive performance, with selected configurations outperforming the evaluated baselines. Sample-size analysis shows that two-mode FockQKAN achieves sample efficiency comparable to QKAN on selected benchmarks, while the benefits of additional modes depend on the task and training sample size. Moreover, varying photon number while keeping the network topology, mode count, and re-uploading depth fixed preserves the number of trainable parameters, allowing different spectral structures to be explored under the same parameter budget.

A bunched Fock input state is used in some of the experiments. Alternative photon-occupation patterns and measurement observables may modify the attainable Fourier coefficients and the resulting learning behavior. Coherent and squeezed inputs offer further possibilities, although their support across photon-number sectors requires extending the fixed photon number formulation~\cite{xie2026PreAsymptotic}. In the single-photon regime, FockQKAN realizes single-qudit data re-uploading with $d=M$. Motivated by the task-dependent inductive bias discussed by Wach et al.~\cite{Wach2023singlequdit}, we interpret the constraints imposed by the encoding, input state, observable, and interferometers as shaping a spectral inductive bias. 

Looking ahead, FockQKAN provides a route from quantum-inspired QKAN models~\cite{jiang2025quantum} toward physically implemented photonic QML. While QKAN evaluates quantum-inspired activation functions through classical computation, FockQKAN formulates these functions using photonic state preparation, programmable interferometers, phase encoding, and measurement. This framework enables the exploration of whether multiphoton interference can offer computational benefits beyond classical implementations. Although the present study relies on classical simulations, advances in programmable photonic processors, photon sources, and detectors could enable experimental realization and allow the practical performance and potential quantum advantage of FockQKAN to be evaluated against competitive classical methods.

\ifarxiv
\section*{Acknowledgment}
Y.-C. Hsu, K.-M. Wu, J.-C. Jiang and C.-H. Lin thank the National Center for High-Performance Computing (NCHC), National Institutes of Applied Research (NIAR), Taiwan, for providing computational and storage resources supported by the National Science and Technology Council (NSTC), Taiwan, under Grants No. NSTC 114-2119-M-007-013.
H.-S. Goan acknowledges support from the NSTC, Taiwan, under Grants No. NSTC 113-2112-M-002-022-MY3, No. NSTC 113-2119-M-002-021, No. NSTC 114-2119-M-002-018, No. NSTC 114-2119-M-002-017-MY3, and from the National Taiwan University under Grants No. NTU-CC-115L8937, No. NTU-CC-115L893704 and No. NTU-CC-115L8512. H.-S. Goan is also grateful for the support of the “Center for Advanced Computing and Imaging in Biomedicine (NTU-115L900702)” through the Featured Areas Research Center Program within the framework of the Higher Education Sprout Project by the Ministry of Education, Taiwan, the support of Taiwan Semiconductor Research Institute through the Joint Developed Project and the support from the Physics Division, National Center for Theoretical Sciences, Taiwan. 
E.-J. Kuo acknowledges financial support from the NSTC of Taiwan under Grant No.~NSTC~114-2112-M-A49-036-MY3.
The authors thank NVIDIA AI Technology Center (NVAITC) and NVIDIA Quantum team for their technical support.
\fi

\bibliographystyle{IEEEtran}
\bibliography{reference}

\end{document}